TOPICAL REVIEW

# Emergent Magnetism at Oxide Interfaces: Insights from XMCD, X-ray Spectroscopy, and Scattering

Sharup Sheikh[1], Jay R. Paudel[1,2], Abigail M. Derrico[1,3], Uditha M. Jayathilake[1], Christoph Klewe[4], Mikhail Kareev[5], John W. Freeland[6], Jak Chakhalian[5,*] and Alexander X. Gray[1,*]

[1] *Department of Physics, Temple University, Philadelphia, Pennsylvania 19122, USA*

[2] *Chemical Sciences Division, Lawrence Berkeley National Laboratory, Berkeley, California 94720, USA*

[3] *Department of Physics, University of California, Berkeley, California 94720, USA*

[4] *Advanced Light Source, Lawrence Berkeley National Laboratory, Berkeley, California 94720, USA*

[5] *Department of Physics and Astronomy, Rutgers University, Piscataway, New Jersey 08854, USA*

[6] *Advanced Photon Source, Argonne National Laboratory, Argonne, Illinois 60439, USA*

* *Correspondence to axgray@temple.edu and jak.chakhalian@rutgers.edu*

## Abstract

Interfaces between nominally non-ferromagnetic oxides can host magnetic states that are absent from either bulk constituent. Identifying the microscopic origin of these states is difficult because changes in valence and magnetic order often extend over only one or a few unit cells at a buried interface. In this Topical Review, we examine how X-ray magnetic circular dichroism (XMCD) can be combined with complementary synchrotron-based X-ray spectroscopy and scattering to move from detection of interfacial magnetism to a microscopic description of its origin. The superlattice families considered here pair $CaMnO_3$ with $CaRuO_3$ or with one of two nickelates, $LaNiO_3$ and $NdNiO_3$. XMCD identifies the magnetic sublattices, including both Mn and Ni in $NdNiO_3/CaMnO_3$. Hard X-ray photoemission probes buried electronic states. Comparing valence profiles from standing-wave photoemission with magnetic profiles from resonant scattering or reflectivity can show how closely the magnetic response follows the electronic reconstruction. In these systems, changes in valence and metal-oxygen bonding can open exchange pathways at the interface. The strength of these pathways depends on local symmetry and defects. In the nickelate superlattices, it also depends on the electronic states available in the neighboring layer. We conclude by discussing how element- and depth-resolved X-ray probes can extend this framework into the time domain and toward active control of interfacial magnetism.

**Keywords** - oxide interfaces, emergent magnetism, XMCD, X-ray spectroscopy, resonant X-ray scattering, standing-wave photoemission, oxide superlattices

## 1. Introduction

Perovskite and related transition-metal oxides provide a particularly rich setting in which charge, spin, orbital, and lattice degrees of freedom are strongly coupled. Their electronic phases can therefore be reorganized by changes that are modest on the atomic scale. For example, even a small displacement of an oxygen atom can change a metal-oxygen-metal bond angle. Changes in bonding or transition-metal valence can then shift the balance between metallic and insulating behavior or between antiferromagnetic and ferromagnetic order [1]. Mixed-valent manganites provide a classic example of the role of valence. In these materials, electron hopping between $Mn^{3+}$ and $Mn^{4+}$ sites favors ferromagnetic alignment through the double-exchange mechanism introduced by Zener and placed on a microscopic footing by Anderson and Hasegawa [2-3]. In artificial oxide heterostructures, this sensitivity allows electronic reconstruction at the interface between atomically thin layers to generate phases absent from either bulk constituent [4-5].

Studies of oxide interfaces illustrate why element-specific and spatially resolved measurements are essential. At $La_{2/3}Ca_{1/3}MnO_3/YBa_2Cu_3O_7$ interfaces, Chakhalian and co-workers combined circularly polarized X-ray absorption with neutron reflectometry to resolve an interfacial magnetic reconstruction and its coupling to the superconducting state [6]. At the $LaAlO_3/SrTiO_3$ interface, where both bulk constituents are nonmagnetic, early magnetotransport measurements revealed magnetic behavior [7], while scanning SQUID microscopy subsequently imaged spatially inhomogeneous ferromagnetic patches coexisting with superconductivity [8]. Element-specific Ti *L*-edge X-ray magnetic circular dichroism (XMCD) then traced the in-plane ferromagnetism to $Ti^{3+}$-derived states with predominantly $d_{xy}$ orbital character [9]. Related polarization-dependent X-ray absorption measurements further showed that the interfacial Ti magnetic response is highly sensitive to oxygen stoichiometry and can be suppressed by oxygen annealing, suggesting that the oxygen vacancy concentration is an important control parameter [10].

A conventional magnetometer measures the net moment of an entire superlattice. It averages over the constituent layers and cannot identify the element carrying the moment. Linking the moment to an electronic reconstruction requires additional information about how the moment is distributed with depth. These ambiguities are particularly acute in superlattices assembled from two materials that are individually nonferromagnetic. In an early study of $CaMnO_3/CaRuO_3$, Takahashi and co-workers observed a ferromagnetic-like transition near 95 K. The magnitude of the magnetic signal scaled with interface density, pointing to magnetism generated at the interface between antiferromagnetic $CaMnO_3$ (CMO) and paramagnetic metallic $CaRuO_3$ (CRO) [11]. Later studies of a related class of nickelate/manganite heterostructures showed that the magnetic state could depend strongly on the electronic state of the neighboring nickelate. In $LaNiO_3/CaMnO_3$ (LNO/CMO), for example, interfacial ferromagnetism was strongest when LNO remained metallic. The moment was localized predominantly on the CMO side of the interface [12].

To design an interface that stabilizes a particular many-body state, we need to understand how the atomic structure and electronic configuration of the interface give rise to magnetism. Once we identify the magnetic element, we can compare the depth profile of its polarization with the region in which its valence changes. Examining the two chemically inverted interfaces in a superlattice separately can reveal differences that an average moment conceals. Tuning the electronic state of one layer then tests how strongly the moment in the neighboring layer depends on that state.

XMCD makes this test element-specific by probing the magnetic polarization at a selected absorption edge. This Review was prepared for the Focus Collection in honor of Professor Gerrit van der Laan, whose pioneering contributions to X-ray magnetic dichroism underpin much of the element-specific methodology discussed here. In 1985, Thole, van der Laan, and Sawatzky predicted a strong polarization dependence of X-ray absorption at the rare-earth $M_{4,5}$ edges [13]. Measurements with linearly polarized X-rays confirmed this prediction the following year [14]. Subsequent work established the strong dichroic response at the $2p$ absorption edges of $3d$ transition-metal ions and clarified how crystal-field, exchange, and spin-orbit interactions shape the spectra [15]. Magneto-optical sum rules then connected integrated dichroism to orbital and spin-related ground-state quantities [16-17]. These developments made it possible to identify the magnetic element and probe the electronic character of the absorbing ion. Reviews by van der Laan and Figueroa [18] and by Vaz and co-workers [19] describe these applications.

For buried oxide interfaces, however, element specificity alone cannot tell us how far the magnetization extends. Conventional XMCD measures a depth-weighted average over the detection volume, so a small dichroic signal can correspond either to a strongly magnetized ultrathin layer or to weaker magnetization extending over a larger volume. Resonant magnetic scattering and reflectivity provide complementary depth information because interference makes the measured magnetic asymmetry sensitive to the depth distribution of the magneto-optical constants. In an early example, Dürr, van der Laan, and co-workers used circular dichroism in resonant magnetic scattering to recover the magnetic depth profile of ultrathin FePd films [20]. Van der Laan later described how tuning the photon energy can make such measurements sensitive to the site or valence of a particular element in a multilayer [21].

Photoemission provides the electronic information needed to interpret the magnetic depth profile. Hard X-ray photoelectron spectroscopy (HAXPES) probes the occupied valence band and core-level chemical states of buried layers [22-24]. Standing-wave X-ray photoelectron spectroscopy (SW-XPS) adds tunable depth selectivity by using the interference field generated near a multilayer Bragg condition. Translating the standing wave through the superlattice changes the relative spectral weights of interfacial and layer-interior electronic configurations within the same buried constituent [25-26]. Comparing the resulting spectra with the magnetic depth profile can reveal how closely the moment follows the valence change.

These complementary probes allow us to compare three $CaMnO_3$-based systems that share an antiferromagnetic constituent but differ in the role played by the neighboring oxide. In CMO/CRO, the first task is to identify the magnetic element and locate the induced moment. LNO/CMO offers a way to test how the electronic reconstruction gives rise to that moment because the nickelate can be tuned through a metal-insulator transition. In $NdNiO_3/CaMnO_3$ (NNO/CMO), interfacial reconstruction can also induce a moment on Ni.

## 2. XMCD, X-ray spectroscopy, and scattering at buried interfaces

Conventional XMCD identifies the magnetic element but averages its response over the depth sampled. At a buried interface, does the polarization peak where the electronic structure changes? HAXPES probes occupied states in buried layers, and standing-wave XPS can distinguish the electronic configurations at the interface from those in the layer interior. Resonant magnetic scattering and reflectivity supply the magnetic depth profile needed for this comparison.

At a transition-metal $L$ edge, electric-dipole transitions promote $2p$ core electrons into empty $3d$-derived states. Spin-orbit splitting of the $2p$ level produces the $L_3$ and $L_2$ edges. The multiplet line shapes are sensitive to the local valence. Crystal fields and hybridization shape the states available for excitation, while exchange contributes to the multiplet splitting. Circular polarization couples differently to states with opposite angular-momentum projections, so reversing photon helicity or magnetization reverses the dichroic contribution to the absorption. The magneto-optical sum rules developed in the early 1990s connect integrated dichroism to orbital and spin-related ground-state quantities [16-17]. In $3d$ transition-metal oxides, overlapping multiplets can make the $L_3$ and $L_2$ intensities difficult to separate, and saturation effects can distort their integrals. Extracting an absolute moment also requires an estimate of the $3d$-hole count and, for the spin moment, the magnetic-dipole contribution. Here we use XMCD chiefly to identify the element and electronic configuration carrying the polarization and to follow how that polarization changes with temperature or magnetic field.

Depth averaging in conventional XMCD is an important limitation when the magnetic region occupies only one or two unit cells. A small relative XMCD signal can represent either a substantial local moment whose signal is diluted by absorption from nonmagnetic atoms of the same element or a weaker polarization spread over a larger volume. Resonant X-ray magnetic reflectivity (XRMR) and resonant magnetic scattering add depth sensitivity because the complex X-ray optical constants become both element specific and magnetization dependent near an absorption edge. Interference among reflections from different interfaces makes the helicity-dependent intensity sensitive to the position and shape of the magneto-optical profile [21,27]. Structural parameters such as layer thickness, roughness, and interdiffusion should be constrained by nonresonant or polarization-averaged data before the magnetic contribution is fitted.

As van der Laan emphasized, measuring dichroism in the scattered beam extends XMCD and X-ray magnetic linear dichroism (XMLD) into reciprocal space [20,21]. Modern oxide-superlattice analyses apply this principle by combining measurements over a broad range of momentum transfer with detailed X-ray optical modeling to reconstruct continuous magneto-optical profiles. The width of the reconstructed profile can reflect a gradual decay of the magnetic polarization. Chemical roughness or intermixing at the interface can broaden it further.

Photoemission complements these magnetic depth profiles by probing occupied states and using core-level spectra to characterize local chemical environments. HAXPES produces high-energy photoelectrons with long inelastic mean free paths and can access buried valence bands and core levels through many nanometers of oxide [22]. SW-XPS adds tunable depth selectivity by exploiting the interference field generated near a multilayer Bragg condition. Scanning the incidence angle translates the standing-wave antinodes through the superlattice, so element-specific rocking curves and line-shape changes help distinguish interfacial electronic configurations from those in the layer interior. In favorable correlated-oxide superlattices, the effective depth resolution approaches one pseudocubic unit cell [25,26].

A particular advantage of SW-XPS is that it compares interface- and interior-weighted spectra from the same buried layer, reducing ambiguities associated with separate reference samples. At each incidence angle, photoelectrons reach the detector from several depths. The standing-wave intensity and attenuation of the escaping electrons set the relative contribution from each depth. Calculating these weights for the measured layer structure shows which angles emphasize the interface or the layer interior [25,26]. Quantitative conclusions are therefore strongest when line-shape changes are tracked throughout the angular scan and the structural parameters are independently constrained.

In LNO/CMO, for example, the proposed role of itinerant nickelate electrons in Mn double exchange leads to two related predictions. When LNO becomes insulating, both the interfacial Mn valence gradient and the Mn magnetic polarization should weaken. SW-XPS probes the valence gradient, while Mn-edge XMCD independently probes the magnetic polarization.

Across these measurements, depth-resolved trends can be easier to compare than absolute values. For example, the XMCD amplitude can vary with the applied field and temperature. For a given magnetic state, it also depends on the measurement geometry and on the fraction of sampled atoms of the selected element that are polarized [18-19]. Fitted magnetic thicknesses depend on the treatment of roughness and intermixing, and SW-XPS valence estimates are weighted averages over the depths sampled. We therefore compare the position of each element’s maximum magnetic polarization with the region where its valence changes. We then ask how that spatial relationship varies with growth sequence or a controlled perturbation.

## 3. Origin and depth profile of the interfacial magnetism in $CaMnO_3/CaRuO_3$

CMO/CRO illustrates how XMCD identifies the element that carries an interfacial moment and how resonant scattering measures the depth over which its polarization extends. Bulk CMO is a G-type antiferromagnetic Mott insulator with nominal $Mn^{4+}$, while bulk CRO is a correlated paramagnetic metal. The observation of a ferromagnetic-like transition in CMO/CRO superlattices therefore immediately suggested that the interface reorganizes the exchange interactions [11]. Theory predicted that a small leakage of carriers from metallic CRO into the interfacial CMO layer could create $Mn^{3+}/Mn^{4+}$ mixed valence and stabilize ferromagnetic double exchange against the antiferromagnetic background [28]. The predicted charge transfer was small, however, making a direct valence-based experimental test difficult. We return below to how such a small transfer could polarize several Mn sites.

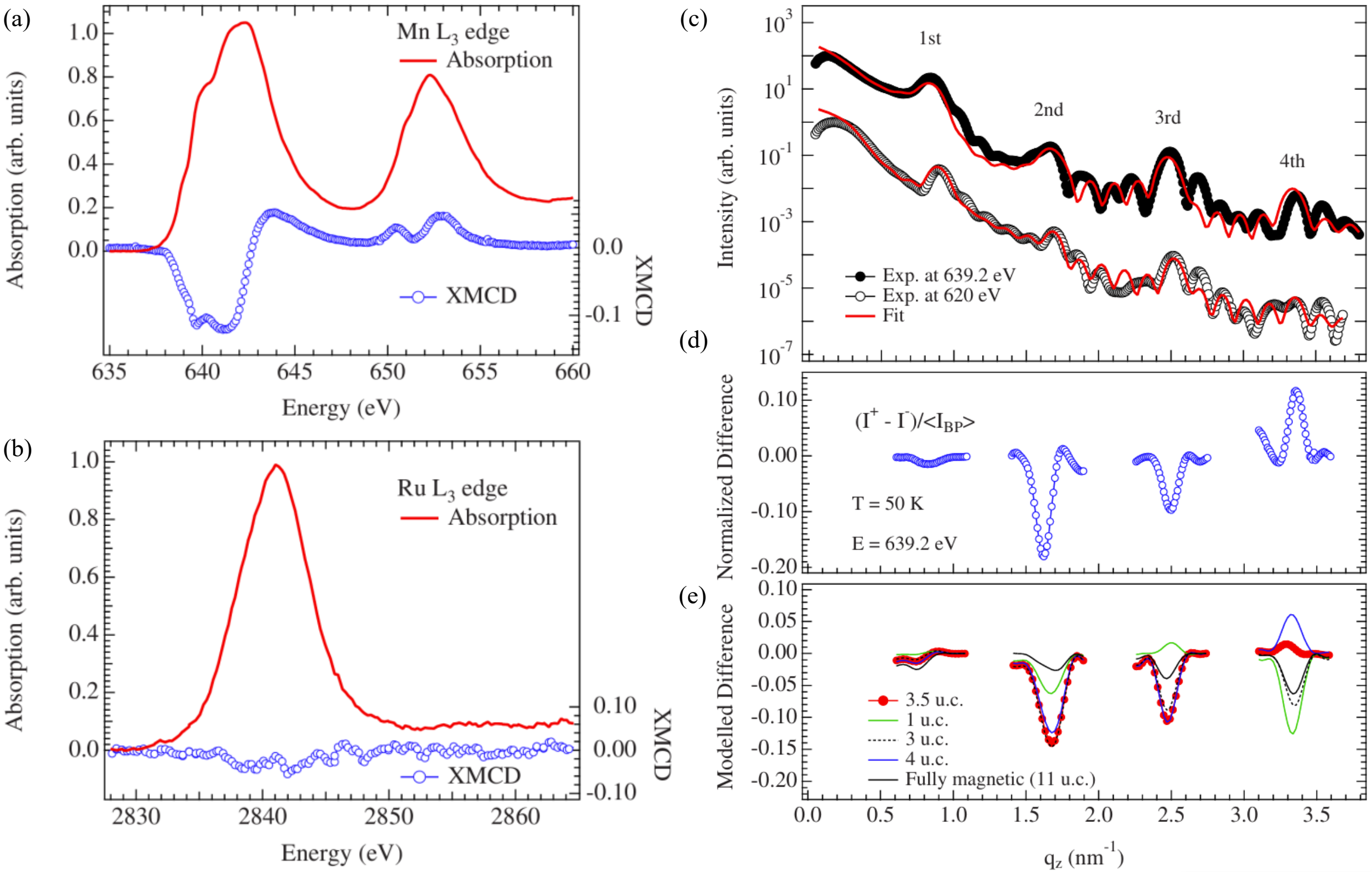

**Figure 1.** Element-specific magnetism and resonant magnetic depth sensitivity in $CaMnO_3/CaRuO_3$ superlattices. (a) Mn $L_3$-edge absorption and XMCD show a sizable Mn magnetic response. (b) Ru $L_3$-edge absorption and XMCD show at most a small Ru contribution within the experimental uncertainty. (c) Specular reflectivity measured on and below the Mn $L_3$ resonance. (d) Reflectivity differences measured for opposite magnetic-field directions at the superlattice Bragg peaks. (e) Calculated normalized magnetic differences for different assumed thicknesses of the magnetized CMO interface region. Within the symmetric step-profile model, the scattering data favor a magnetic response extending about 3.5 unit cells into CMO. Adapted with permission from Freeland *et al.* [29]. Copyright 2010 American Physical Society.

Freeland and co-workers used far-infrared ellipsometry to characterize charge transport in the superlattices [29]. X-ray absorption spectroscopy (XAS) at the Mn and Ru edges indicated valences close to their nominal 4+ configurations, and the optical response of CRO remained similar to that of bulk CRO even for thin layers. Those results were consistent with only modest charge leakage. The dichroic response, by contrast, was unambiguous. As shown in figure 1(a), the Mn $L_3$ edge displayed a sizable XMCD signal at low temperature. The Ru $L_3$-edge signal in figure 1(b) was much smaller and within the systematic uncertainty of the measurement. Thus, the net moment was assigned primarily to Mn in CMO.

The remaining question is how far the Mn polarization extends into CMO. Once the Mn response is normalized to the amount of Mn sampled, the dichroism is too small to be consistent with strong, uniform Mn polarization throughout CMO. One highly polarized Mn layer could give the same average XMCD signal as a weaker polarization spread over several unit cells. Freeland *et al.* distinguished these depth profiles using X-ray resonant magnetic scattering (XRMS) at the Mn $L_3$ edge. Figure 1(c) shows the specular reflectivity, while figure 1(d) shows the reflectivity difference measured for opposite magnetic-field directions at the superlattice Bragg peaks. Because the phase of the magnetic scattering relative to the structural scattering depends on the vertical position of the magnetized Mn, the pattern across successive Bragg orders acts as a fingerprint of the depth profile. Figure 1(e) compares the experimental magnetic differences with simulations for different assumed magnetic thicknesses. Within the symmetric step-profile model used in that work, this comparison ruled out a magnetic region confined strictly to the first interfacial CMO unit cell and favored one extending about 3.5 unit cells into CMO [29].

Freeland et al. proposed that magnetic polarons could reconcile this spatial extent with the small inferred charge transfer [29]. In lightly electron-doped CMO, introducing $Mn^{3+}$-like configurations with an occupied $e_g$ orbital can favor local double exchange, so one carrier may polarize several Mn sites within the antiferromagnetic background [2-3]. The magnetic response can therefore extend beyond the region in which the extra charge resides.

Nanda, Satpathy, and Springborg predicted that a small transfer of carriers from metallic CRO into the first few CMO planes would stabilize ferromagnetic alignment near the interface while CMO farther from the interface would remain antiferromagnetic [28]. A depth-averaged Mn valence close to 4+ therefore does not rule out interfacial double exchange because a few-percent transfer confined to one or two layers is strongly diluted in an average spectrum.

In related CMO/CRO superlattices, He *et al.* combined polarized neutron reflectometry with the CMO-thickness dependence of the exchange-bias field to infer a ferromagnetic region only about one CMO unit cell thick. They also observed a change in Mn valence at the interface and reported exchange bias [30]. Grutter *et al.* then demonstrated that the interfacial ferromagnetism itself can be switched on or strongly suppressed by changing the symmetry of the oxygen-octahedral connectivity across the CMO/CRO interface [31]. Symmetry-matched interfaces supported the interfacial CMO ferromagnetic state. The authors attributed its suppression at symmetry-mismatched interfaces to reduced charge transfer when frustrated bonding weakens orbital overlap.

These early CMO/CRO studies established that the induced moment resides primarily on Mn and that its apparent spatial extent and magnitude depend on the superlattice structure. Paudel *et al.* later revisited this question using a [4 u.c. CMO/4 u.c. CRO]×10 superlattice and a more tightly constrained polarization-dependent resonant reflectivity analysis [32]. Their aim was to reconstruct the shape of the Mn-specific magneto-optical response and compare it at the two interfaces.

The analysis used $q_z$-dependent reflectivity both off resonance and at the Mn $L_3$ and $L_2$ edges to determine a self-consistent chemical and structural profile. The same structural model then constrained the fit to the circular-polarization asymmetry. Figure 2(a) shows the experimental and fitted reflectivity asymmetry at both Mn edges together with the resulting magneto-optical depth profile. The large number of oscillatory features across the measured $q_z$ range provides strong depth sensitivity because their relative amplitudes and phases depend on the position of the magnetic material. The reconstructed profile is centered in the interfacial CMO unit cells and has a Gaussian-like shape, with a full width at half maximum of approximately 8.5 Å, corresponding to about 2.3 pseudocubic unit cells. On the CMO side, the width may reflect a gradual decay of Mn polarization. On the CRO side, the measured interfacial roughness and intermixing contribute to the apparent width.

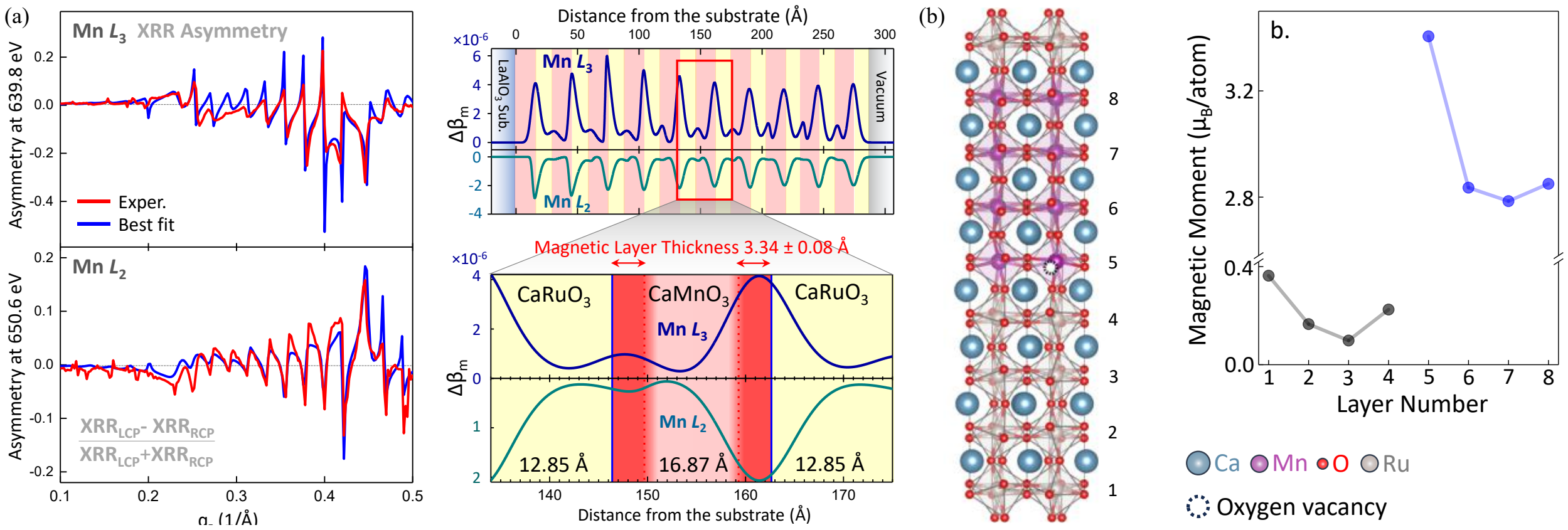

**Figure 2.** Refined magneto-optical depth profiling of $CaMnO_3/CaRuO_3$. (a) $q_z$-dependent reflectivity XMCD asymmetry at the Mn $L_3$ and $L_2$ edges and the corresponding reconstructed profile show an interface-centered but continuously broadened magnetic response with pronounced inequivalence between chemically inverted interfaces. (b) DFT calculations with an interfacial oxygen vacancy show that defect chemistry can strongly enhance the Mn moment at one interface. Adapted from Paudel *et al.* [32] under CC BY 4.0. © 2024 The Authors. Published by the American Chemical Society.

The continuous profile helps reconcile the different magnetic length scales reported for CMO/CRO. The earlier studies fitted magnetic slabs with thicknesses ranging from one to several unit cells. The two-to-three-unit-cell width reported for the continuous profile measures the distance between the half-maximum points. Differences in interface quality across the superlattice architectures and in the applied magnetic fields also complicate a numerical comparison. These studies consistently locate the Mn magnetism near the CMO/CRO interface. The later reflectivity analysis also allowed for different magnetic amplitudes at the two chemically inverted interfaces.

The magnetic inequivalence of the two interfaces is the most striking result of the later experiment. The amplitudes of the fitted magnetic responses at the chemically inverted CMO/CRO and CRO/CMO interfaces differ by approximately a factor of 5.5 in the depth-resolved reflectivity model. Independent depth-averaged XMCD measurements on structures with opposite surface terminations showed a qualitatively consistent asymmetry, although the ratio was smaller, possibly because the signal includes contributions from deeper interfaces. Constraining the fit to use identical magnetic amplitudes at the two interfaces produced a substantially poorer fit to the data [32]. Thus, a nominally periodic superlattice can contain interfaces that are chemically related but magnetically very different.

Reversing the deposition sequence can change the interfacial termination and the local oxygen chemical potential during growth. The two interfaces may also differ in the extent of cation intermixing and in the way adjacent octahedra connect.

Could oxygen vacancies account for the different Mn moments at the two interfaces? Paudel et al. used first-principles calculations to investigate the microscopic origin of the interfacial ferromagnetism and its dependence on growth sequence. Layer-resolved calculations found charge redistribution from Ru-containing layers toward Mn-containing layers and enhanced Mn moments near the interface, supporting a double-exchange picture driven by Ru-to-Mn electronic reconstruction. When an oxygen vacancy was introduced near one interface, the calculated Mn moment increased substantially at that interface, as illustrated in figure 2(b), whereas other tested structural variants did not generate a comparable asymmetry [32]. An oxygen vacancy changes the local coordination of the transition metals. The accompanying changes in valence and covalency can alter magnetic exchange across the interface. The calculations identify one possible origin of the measured asymmetry. Differences in intermixing or local octahedral connectivity could also contribute. Resolving the magnetic profile at each interface makes it possible to test how defect chemistry affects the local Mn polarization.

Growth orientation also influences the interfacial magnetism, as Kane *et al.* showed in (111)-oriented CMO/CRO superlattices [33]. Mn $L$-edge XAS/XMCD directly identified low-temperature magnetic polarization on Mn, while polarized neutron reflectometry was required to assess the magnetization in the Ru-containing layers because Ru-edge XMCD was not experimentally accessible in that study. The neutron analysis favored a net magnetization extending into CRO near the interface, and the total magnetization was roughly three times that of the conventional (001) superlattices. The comparison with (001) superlattices thus links the growth orientation to the magnitude of the interfacial moment and its distribution between the two oxides.

For the (001) CMO/CRO superlattices, XMCD identifies Mn as the main source of the interfacial moment. Resonant scattering and reflectivity locate its maximum near the interface and reveal differences in Mn polarization between the two chemically inverted interfaces. The (111) measurements indicate that the net magnetization can also extend into CRO when the growth orientation changes.

The depth distribution of the charge that accompanies this magnetism remains less certain. A small charge transfer could polarize several neighboring Mn sites [28,29,32]. How closely the charge and magnetic depth profiles coincide at an individual interface remains unresolved [30,33]. In LNO/CMO, standing-wave photoemission addresses this question by probing changes in valence on both sides of the buried interface.

## 4. Electronic control of interfacial magnetism in $LaNiO_3/CaMnO_3$

In LNO/CMO, varying the thickness of the nickelate provides a way to test how its electronic state affects the interfacial Mn moment. Bulk LNO is a correlated paramagnetic metal. In sufficiently thin layers, dimensional confinement acts together with structural distortions and electronic correlations to suppress the low-energy spectral weight, and LNO becomes insulating [34-36]. CMO remains an antiferromagnetic insulator. A foundational study by Grutter *et al.* combined Mn-edge XMCD with polarized neutron reflectometry to establish that the emergent magnetic response is predominantly Mn derived and localized near the LNO/CMO interface. The moment was much larger when the LNO layers remained metallic, providing an early link between nickelate transport and interfacial Mn magnetism [12].

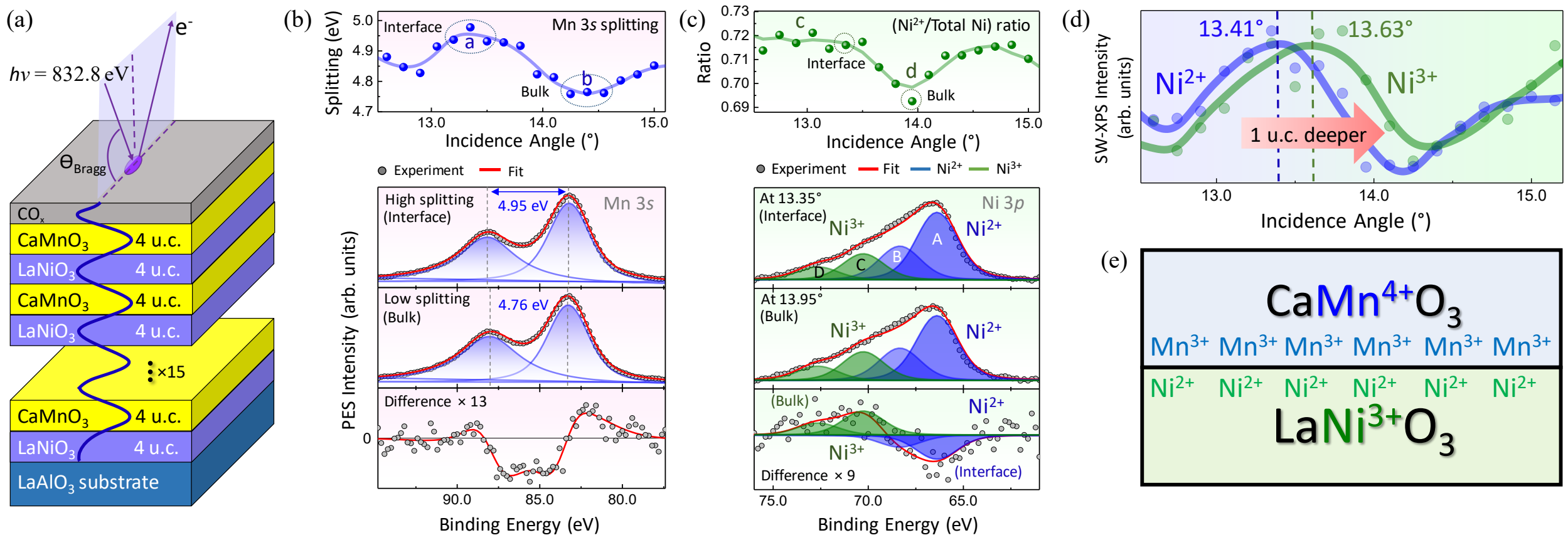

**Figure 3.** Depth-resolved valence reconstruction at $LaNiO_3$/$CaMnO_3$ interfaces. (a) Schematic of the SW-XPS measurement geometry and LNO/CMO superlattice. (b) Depth-dependent Mn 3*s* response showing enhanced $Mn^{3+}$ character near the buried interface. (c) Depth-dependent Ni 3*p* response showing enhanced $Ni^{2+}$ character near the interface. (d) Separate standing-wave rocking curves of the $Ni^{2+}$- and $Ni^{3+}$-derived Ni 3*p* components show that the $Ni^{2+}$-derived spectral weight lies approximately one pseudocubic unit cell closer to the interface than the $Ni^{3+}$-derived weight. (e) Schematic representation of the interfacial electronic valence reconstruction. Adapted with permission from Chandrasena *et al.* [42]. Copyright 2018 American Physical Society.

Flint *et al.* interpreted their XAS and XMCD spectra together with resonant X-ray scattering measurements as evidence for a second possible exchange channel associated with polar compensation. Interfacial $Ni^{2+}$ can support ferromagnetic $Ni^{2+}$-O-$Mn^{4+}$ superexchange in addition to $Mn^{3+}$-O-$Mn^{4+}$ double exchange enabled by electron transfer toward CMO [37]. Flint *et al.* also found that increasing the LNO thickness in superlattices with four-unit-cell CMO layers suppressed the in-phase rotations of the CMO oxygen octahedra about the growth axis. The increase from five to eight unit cells more than tripled the saturation moment per interfacial Mn [38].

Compensation of the polar mismatch, for example through oxygen-vacancy formation, can change the interfacial Ni valence. Crystal symmetry and growth orientation also influence the balance between $Mn^{3+}$/$Mn^{4+}$ double exchange and $Ni^{2+}$-O-$Mn^{4+}$ superexchange [37-41]. What remained unclear was where the Mn and Ni valences changed within each layer and how those changes related to the interfacial moment.

To locate these valence changes, Chandrasena *et al.* used SW-XPS to compare the valences near the buried interfaces with those in the interiors of nominally four-unit-cell LNO and CMO layers [42]. The standing-wave field was translated through the superlattice by scanning the grazing-incidence angle across the Bragg condition, and the Mn 3*s* multiplet splitting was used as an empirical indicator of average Mn valence. Figure 3(a) shows the SW-XPS measurement geometry and superlattice structure, while figure 3(b) shows the depth-dependent Mn 3*s* response. Interface-sensitive Mn spectra show a larger multiplet splitting than layer-interior spectra, indicating a lower average Mn valence and enhanced $Mn^{3+}$ character near the interface.

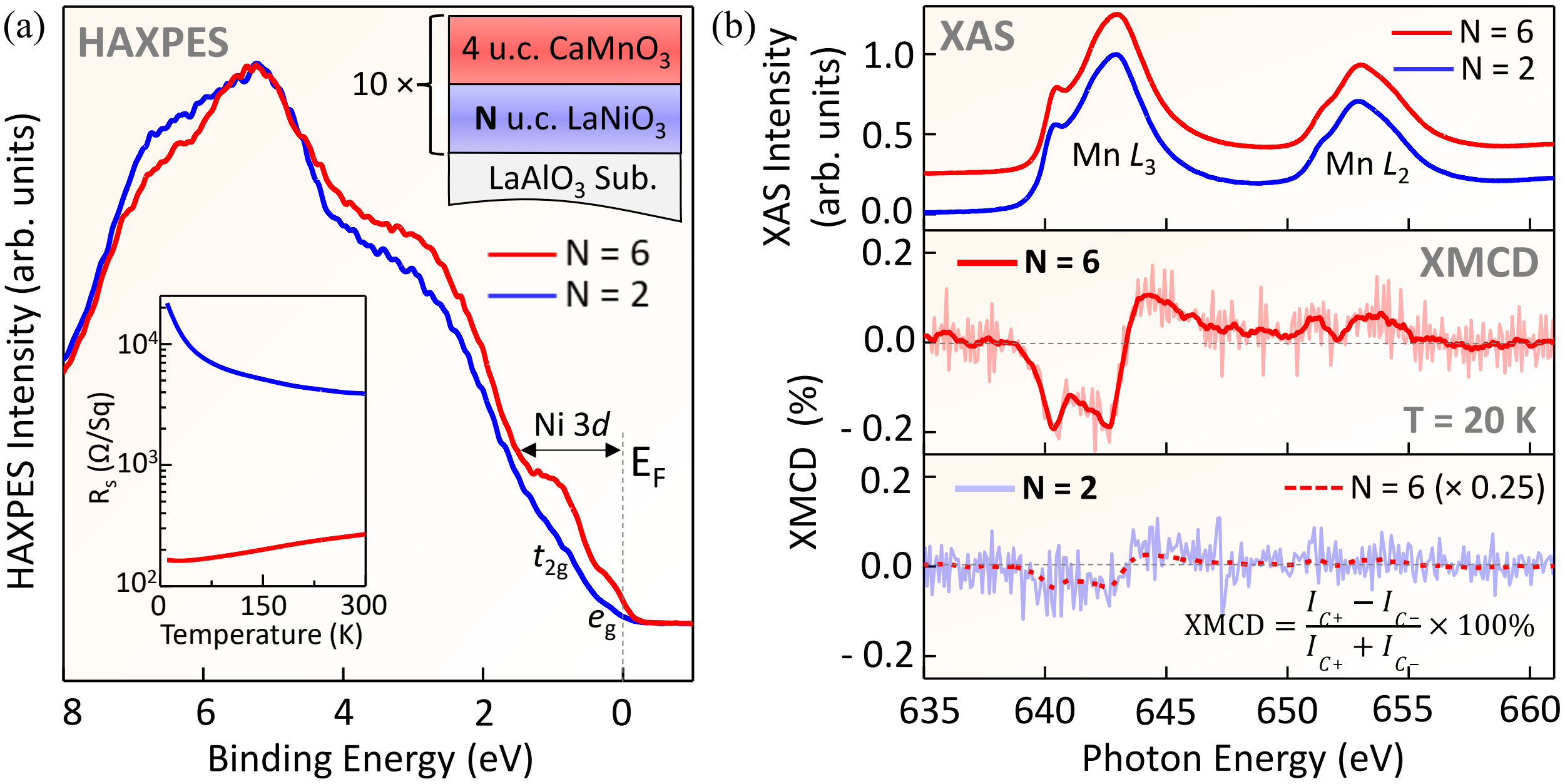

**Figure 4.** Electronic-state control of interfacial magnetism in $LaNiO_3/CaMnO_3$. (a) Bulk-sensitive HAXPES valence-band spectra and transport distinguish metallic six-unit-cell LNO from insulating two-unit-cell LNO. (b) Mn $L_{2,3}$-edge XAS/XMCD show a strong Mn magnetic response in the metallic superlattice and a strongly suppressed response in the insulating structure. Reprinted with permission from Paudel *et al.* [43]. Copyright 2023 American Physical Society.

The Ni side of the same interface also showed a change in valence. Fits to the Ni 3*p* line shape resolved $Ni^{2+}$- and $Ni^{3+}$-derived components, and their standing-wave rocking curves were offset from one another in angle. Figure 3(c) shows how the Ni 3*p* line shape varies with depth. The relative shift of the two rocking curves in figure 3(d) places the $Ni^{2+}$-derived weight roughly one pseudocubic unit cell closer to the interface than the $Ni^{3+}$-derived weight.

This result is important conceptually because it shows that a single charge-transfer value cannot fully describe the interfacial reconstruction. Both transition-metal sublattices change their local electronic configurations, and several microscopic processes can contribute. In metallic LNO, leakage of itinerant Ni-derived carriers toward CMO provides a route to enhanced $Mn^{3+}$ character and $Mn^{3+}/Mn^{4+}$ double exchange. At the same time, polar mismatch and oxygen vacancies can increase the interfacial $Ni^{2+}$ population and permit $Ni^{2+}$-O-$Mn^{4+}$ superexchange [37,39,40]. The resulting interfacial valence reconstruction is summarized schematically in figure 3(e). The 2018 measurements placed these reconstructed valence states in the same interfacial region where earlier studies had located the magnetism, but by themselves did not establish which channel controlled the magnitude of the moment.

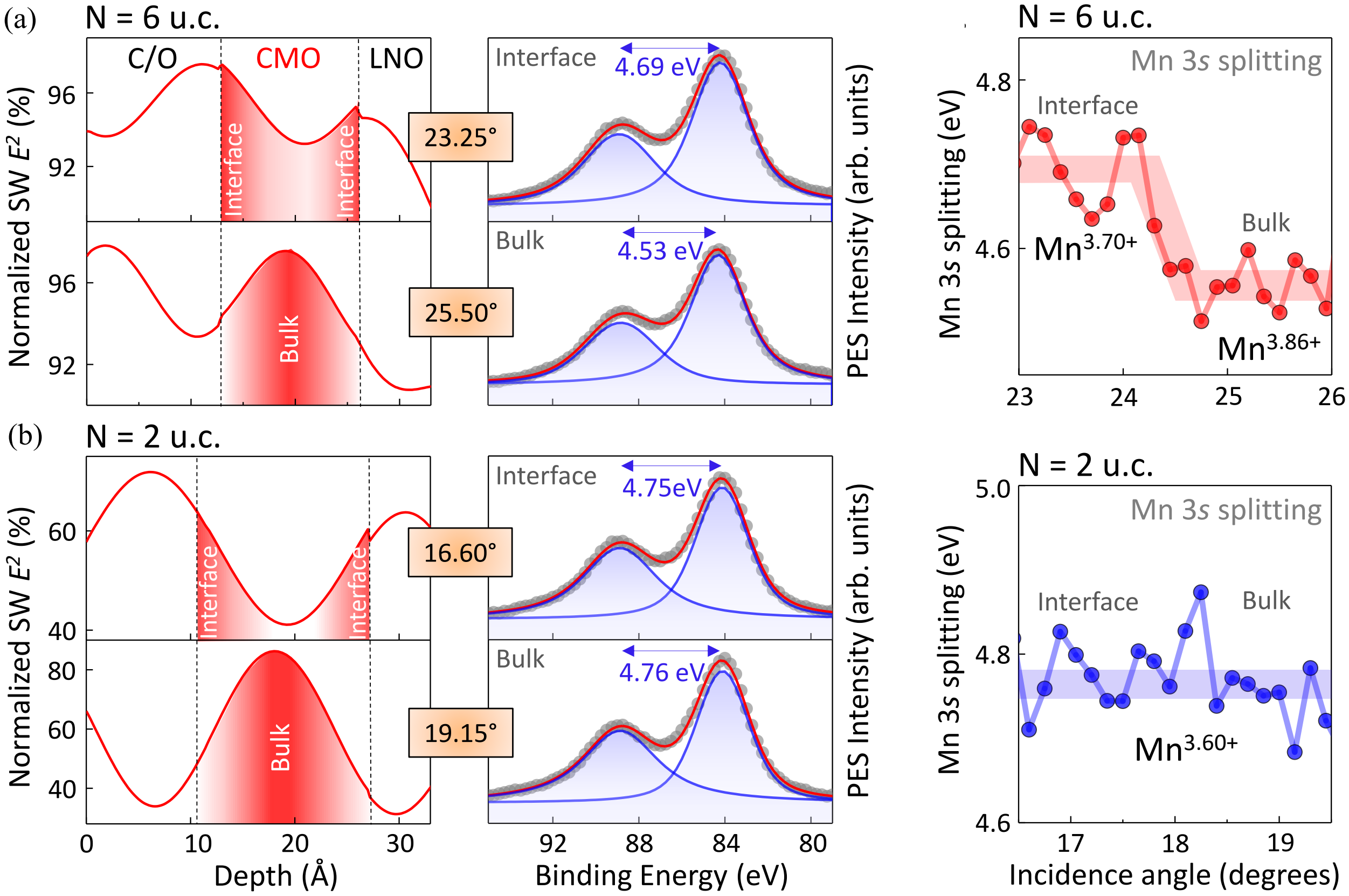

**Figure 5.** Direct depth-resolved test of charge transfer in metallic and insulating $LaNiO_3/CaMnO_3$. Standing-wave simulations and Mn 3*s* measurements show an interface-specific Mn valence reduction in the metallic N = 6 superlattice (a) but no comparable interface-to-interior change is resolved in the insulating N = 2 structure (b). Here, N is the LNO thickness in unit cells. Adapted with permission from Paudel *et al.* [43]. Copyright 2023 American Physical Society.

To test the role of itinerant carriers, Paudel *et al.* compared otherwise closely related structures containing either six-unit-cell metallic LNO or two-unit-cell insulating LNO, while keeping the CMO thickness fixed [43]. In the thin-LNO sample, HAXPES shows a pronounced loss of Ni 3*d*-derived spectral weight near the Fermi level, consistent with the large increase in sheet resistance (figure 4(a)). The Mn XMCD measurements in figure 4(b) show a clear Mn $L_{2,3}$-edge dichroic response for the metallic six-unit-cell LNO superlattice but a roughly fourfold smaller response for the two-unit-cell structure. The loss of low-energy nickelate spectral weight thus coincides with a strong reduction in Mn magnetic polarization.

SW-XPS measurements on the same samples compared the depth dependence of the Mn valence in the metallic and insulating superlattices. In the metallic superlattice, the Mn 3*s* multiplet splitting changes systematically as the standing-wave antinode moves from the interface toward the CMO layer interior. The extracted effective Mn valence increases from approximately +3.70 near the interface to +3.86 in the more interior-like region (figure 5(a)). In the insulating two-unit-cell LNO superlattice, figure 5(b), the corresponding interface-to-interior variation is absent within the experimental sensitivity. The Mn 3*s* splitting estimates the mean Mn valence over the depths sampled at each angle. Comparing angles reveals additional Mn reduction near the interface only when LNO is metallic. The magnitude of this reduction is consistent with the scale of charge transfer estimated theoretically [43].

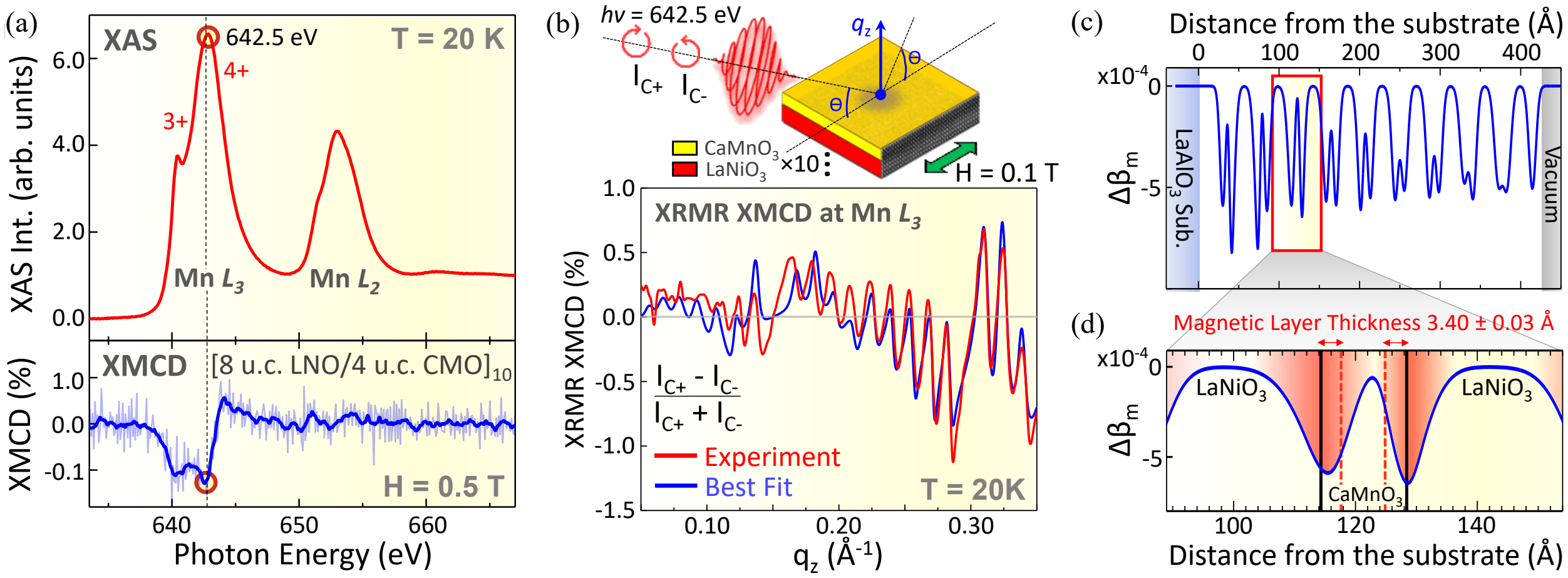

**Figure 6.** Element-specific and depth-resolved magnetic profiling of $LaNiO_3/CaMnO_3$. (a) Mn XAS/XMCD establish mixed $Mn^{3+}/Mn^{4+}$ character and a low-temperature Mn magnetic response. (b) $q_z$-dependent XRMR asymmetry and fit. (c) Reconstructed magneto-optical profile across the superlattice. (d) Magnified profile through one CMO layer, showing that the magnetic maximum resides in the interfacial CMO unit cell. Adapted from Derrico *et al.* [44] under CC BY 4.0. © 2025 The Authors. Published by Wiley-VCH GmbH.

In the metallic superlattice, the presence of itinerant Ni-derived states coincides with a measurable reduction of Mn near the interface and a strong Mn XMCD signal. When LNO becomes insulating, the interfacial valence gradient falls below the sensitivity of SW-XPS and the Mn dichroism weakens. This comparison supports charge transfer from itinerant nickelate states as the main source of Mn double exchange in metallic LNO/CMO. The weak residual magnetic response in superlattices with ultrathin insulating LNO may contain a contribution from defect- or polar-reconstruction-mediated $Ni^{2+}$-O-$Mn^{4+}$ superexchange, but the available data do not uniquely identify its origin [37].

Derrico *et al.* used XAS/XMCD and XRMR to locate the Mn magnetization in an eight-unit-cell LNO/four-unit-cell CMO superlattice before investigating its ultrafast response [44]. The Mn XAS and XMCD spectra in figure 6(a) establish mixed $Mn^{3+}/Mn^{4+}$ character and a low-temperature Mn magnetic signal. The fit to the $q_z$-dependent XRMR asymmetry in figure 6(b) yields the magneto-optical depth profile shown in figure 6(c). The magnetic response peaks in the first CMO unit cell at each interface (figure 6(d)). Within this model, the magnetic slab has a characteristic thickness of 3.40 ± 0.03 Å, approximately one pseudocubic unit cell, while additional broadening of 2.39 ± 1.49 Å reflects interface roughness and interdiffusion. The Mn response decays rapidly away from the interface. Its fitted thickness depends on how the model accounts for interface broadening.

The Suzuki group established that the interfacial Mn moment depends on both the electronic state of LNO and the local bonding geometry [12,37,38,41]. SW-XPS subsequently resolved a change in Mn valence between the interface and the CMO layer interior [42]. Comparing superlattices with metallic and insulating LNO then showed that this valence gradient accompanies the strong Mn magnetic response [43]. In a related metallic superlattice, XRMR located the maximum Mn polarization within the first CMO unit cell [44].

Growth orientation also affects which exchange interaction dominates at the interface. In (111)-oriented LNO/CMO, Flint *et al.* observed Mn- and Ni-edge XMCD together with substantially enhanced interfacial ferromagnetism, which they attributed primarily to stronger $Ni^{2+}$-O-$Mn^{4+}$ superexchange promoted by the polar geometry and increased interfacial connectivity [41]. In related $LaMnO_3/LaNiO_3$ structures, Gibert and co-workers found that the growth sequence changes how Mn and Ni intermix across the interface, affecting both charge transfer and the induced Ni moment [45]. In (111)-oriented $LaMnO_3/LaNiO_3$ superlattices, they attributed the magnetic coupling between $LaMnO_3$ layers to an antiferromagnetic spiral in the intervening several-monolayer $LaNiO_3$ spacer [46]. In LNO/CMO, the strongest Mn response in the (001) structures occurs when LNO is metallic, while growth along (111) can strengthen the Ni-O-Mn exchange pathway.

## 5. Dual-sublattice magnetism in $NdNiO_3/CaMnO_3$ and its implications for interface design

How strongly can interfacial reconstruction polarize the nickelate itself? In NNO/CMO, Sheikh *et al.* found a substantial low-temperature polarization on Ni as well as on Mn [47]. Bulk $NdNiO_3$ is a negative-charge-transfer correlated oxide that undergoes a temperature-driven metal-insulator transition accompanied by structural and antiferromagnetic ordering [48-50]. Bringing NNO into contact with CMO therefore creates an interface at which reconstructed electronic states on both sides can participate in the exchange network.

Sheikh *et al.* combined SW-XPS with Mn and Ni *L*-edge XAS/XMCD to map this reconstruction and connect it to the magnetic response [47]. The Mn 3*s* multiplet splitting was measured as the standing-wave antinode moved through the four-unit-cell CMO layer. The calculated standing-wave profiles in figure 7(a) identify angles that emphasize the interface or the layer interior. The Mn 3*s* spectra at those angles illustrate the change in splitting tracked throughout the Bragg scan. The interface-sensitive splitting corresponds to an effective Mn valence of approximately +3.41, compared with about +3.64 in the more interior-sensitive geometry. Although these effective valences do not directly quantify ionic populations, their depth dependence indicates enhanced $Mn^{3+}$ character near the NNO/CMO interface. This mixed $Mn^{3+}/Mn^{4+}$ environment is compatible with Mn-Mn double exchange.

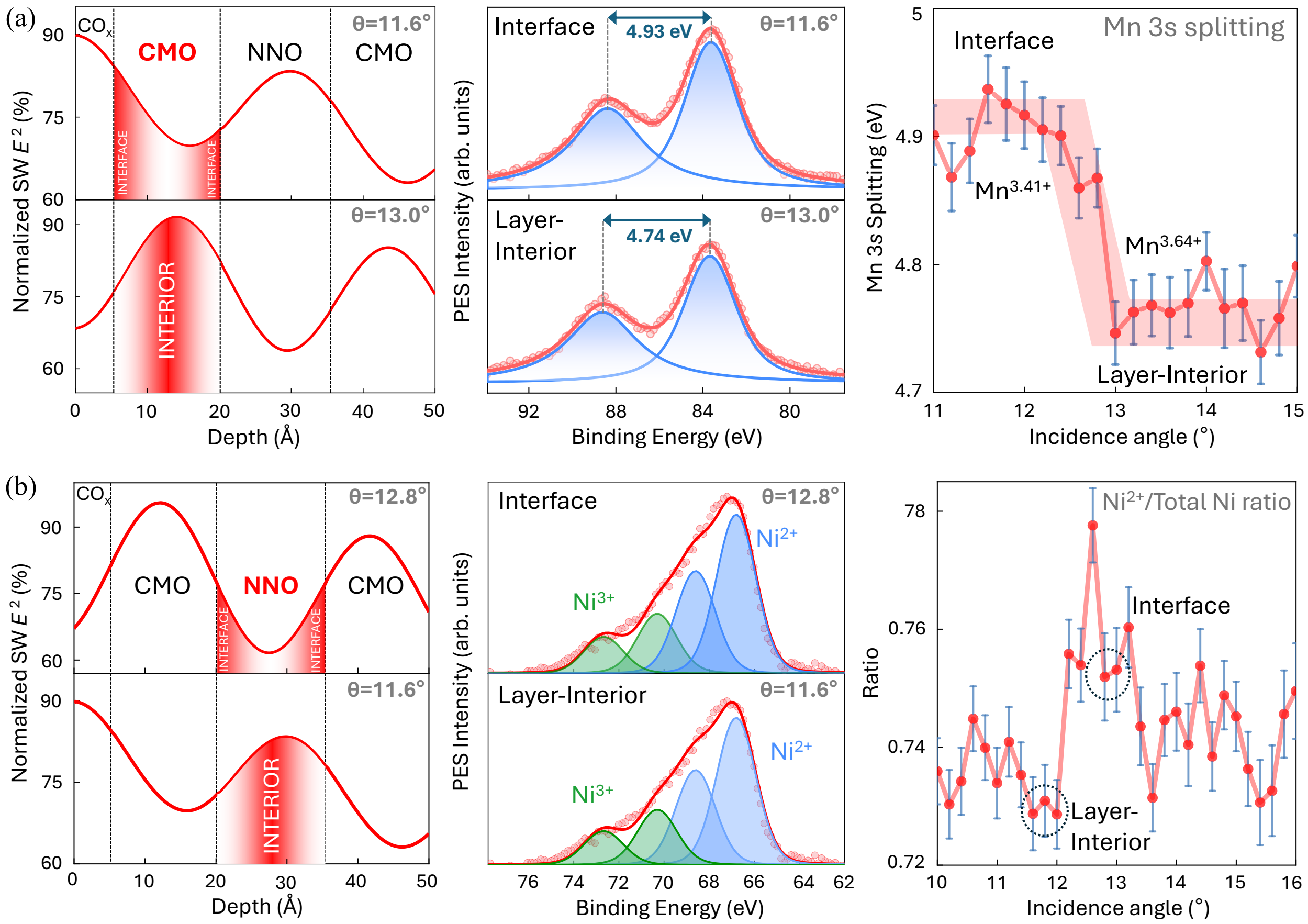

**Figure 7.** Depth-resolved valence reconstruction in $NdNiO_3/CaMnO_3$. (a) Mn 3*s* standing-wave analysis shows enhanced $Mn^{3+}$ character toward the CMO interface. (b) Ni 3*p* standing-wave analysis shows a modest but systematic enhancement of the $Ni^{2+}$-derived component near the NNO/CMO interface. Reproduced from Sheikh et al. [47] under CC BY 4.0. © 2026 The Authors. Published by the American Chemical Society.

Across the same scan, the relative contributions from interfacial Ni and Ni deeper within the NNO layer also change (figure 7(b)). Fits to the Ni 3*p* spectra show a modest but systematic increase in the $Ni^{2+}$-derived fraction at angles that emphasize the interface. A simple transfer of an electron from Ni to Mn would oxidize Ni, yet the spectra show enhanced $Ni^{2+}$ and $Mn^{3+}$ character at the interface. In a negative-charge-transfer nickelate, changes in covalency can redistribute hole character between Ni and O orbitals. Polar compensation and variations in oxygen stoichiometry can also shift the measured spectral weights. We therefore describe the observed changes as valence reconstruction.

XMCD provides the magnetic counterpart to these depth-resolved valence changes. At 20 K, the Mn $L_{2,3}$ edge exhibits a clear dichroic response (figure 8(a)), while the room-temperature signal is nearly absent. More strikingly, the Ni $L_{2,3}$ edge also develops a pronounced low-temperature XMCD signal (figure 8(b)). XMCD thus establishes that both sublattices carry a net polarization at low temperature in an applied in-plane magnetic field of 3.5 T. The Ni dichroism is strongest in the $Ni^{2+}$-derived portion of the absorption spectrum. SW-XPS independently shows that this same $Ni^{2+}$-derived component gains weight near the buried interface, linking the Ni magnetic polarization to the reconstructed interfacial electronic state.

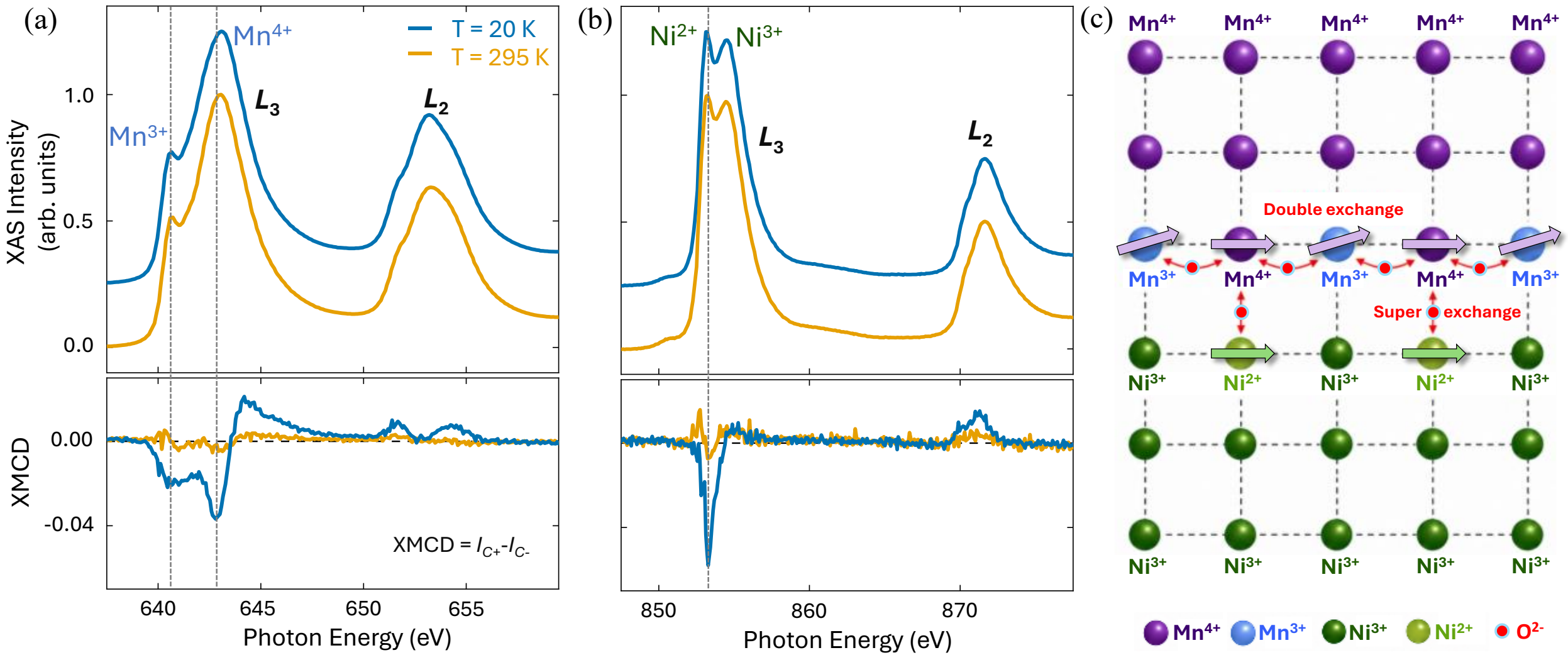

**Figure 8.** Dual-sublattice magnetic response in $NdNiO_3/CaMnO_3$. (a) Mn $L_{2,3}$-edge XAS/XMCD at 20 and 295 K. (b) Ni $L_{2,3}$-edge XAS/XMCD showing that the low-temperature dichroism is strongest in the $Ni^{2+}$-derived spectral component. The spectra in (a) and (b) were measured in an applied in-plane magnetic field of 3.5 T. (c) Exchange model based on the combined SW-XPS and XMCD results. $Mn^{4+}$-O-$Mn^{3+}$ double exchange favors local Mn alignment within CMO, while $Ni^{2+}$-O-$Mn^{4+}$ superexchange can couple interfacial Ni to Mn. Reproduced from Sheikh et al. [47] under CC BY 4.0. © 2026 The Authors. Published by the American Chemical Society.

Figure 8(c) presents a model of the reconstructed exchange network. Mixed $Mn^{3+}/Mn^{4+}$ valence on the CMO side provides the configuration required for double exchange, while the reconstructed $Ni^{2+}$-derived state is compatible with ferromagnetic $Ni^{2+}$-O-$Mn^{4+}$ superexchange according to Goodenough-Kanamori considerations [51-52]. In negative-charge-transfer NNO, the formal valence labels identify states with mixed Ni and O character. Local bonding affects how their occupied orbitals overlap across the interface and thus influences the exchange. Together, the depth-resolved valence reconstruction and the low-temperature Mn and Ni XMCD signals support a cooperative dual-sublattice picture. This result suggests that choosing the neighboring oxide can change which electronic states participate in exchange on each side of the interface.

The three CMO-based interface families raise a common experimental question. How closely does the magnetic depth profile follow the electronic reconstruction? XMCD identifies which elements are polarized, but the same depth-averaged amplitude can arise from strong polarization in one plane or weaker polarization spread over several planes. In CMO/CRO, a small transfer of charge may polarize Mn sites beyond the region where the extra charge resides. Chemical roughness and intermixing can further broaden the measured magneto-optical profile. The location of the magnetic maximum and the way the response evolves with depth can therefore be more reliable than a single estimate of magnetic thickness.

The electronic character of the neighboring oxide helps explain why interfacial charge redistribution has different magnetic consequences in the three systems. In CMO/CRO, a small redistribution of charge is sufficient to perturb the exchange balance of a correlated antiferromagnet [28,29,32]. In metallic LNO/CMO, itinerant nickelate states enable Mn reduction near the interface and a strong Mn magnetic response [43]. In NNO/CMO, valence reconstruction involves both the negative-charge-transfer Ni–O network and the adjacent Mn sites. Both Mn- and Ni-derived configurations are modified and become magnetically active [47]. A formal valence change identifies a reconstructed state. Its effect on exchange depends on which metal and oxygen orbitals carry the charge and how those orbitals overlap across the interface.

Growth sequence can change the termination and local oxygen stoichiometry at the buried interface. Epitaxial strain and growth orientation can also alter how the oxygen octahedra connect across it. These structural changes can affect which exchange pathways are available and the magnitude of the moment they stabilize [32,33,37,38,41,45,46,53,54]. The large magnetic asymmetry between the two CMO/CRO interfaces shows that nominally repeated interfaces can be magnetically inequivalent, while the (111) studies demonstrate that growth orientation can change how the neighboring layer contributes to the interfacial moment. A microscopic description of interfacial exchange should therefore account for defects as well as for the interfacial structure set by growth.

Holding CMO fixed while changing its neighbor offers a way to select the states involved in magnetic exchange. The comparison between LNO and NNO is especially revealing. In (001)-oriented LNO/CMO, the electronic state of LNO controls how strongly the neighboring Mn sites polarize. In NNO/CMO, interfacial reconstruction also produces a net polarization on Ni. Layer thickness and bonding across the interface provide further control over the balance between double exchange and superexchange.

## 6. Outlook and conclusions

The most immediate experimental question is how far the valence change and magnetic polarization each extend from the same buried interface. Many studies compare closely related superlattices optimized for different probes. Small differences in interface structure or oxygen content between specimens can complicate the comparison of electronic and magnetic length scales. On a single superlattice, XAS/XMCD could identify the magnetic element and HAXPES could characterize the occupied states. The valence profile inferred from SW-XPS could then be compared with the magnetic profile from resonant reflectivity, using the same structural interface as the depth origin for both.

Repeating these measurements as a sample is tuned would provide a direct test of the proposed exchange processes. In LNO/CMO, gating could vary the carrier density while XMCD tracks the interfacial Mn response. In CMO/CRO, comparing magnetic depth profiles before and after controlled oxygen exchange could test the proposed role of oxygen vacancies in the magnetic asymmetry between the two interfaces. Varying the strain could probe the role of bond geometry in either system. In NNO/CMO, Mn- and Ni-edge measurements across the nickelate metal-insulator transition could reveal how closely the two magnetic responses track one another.

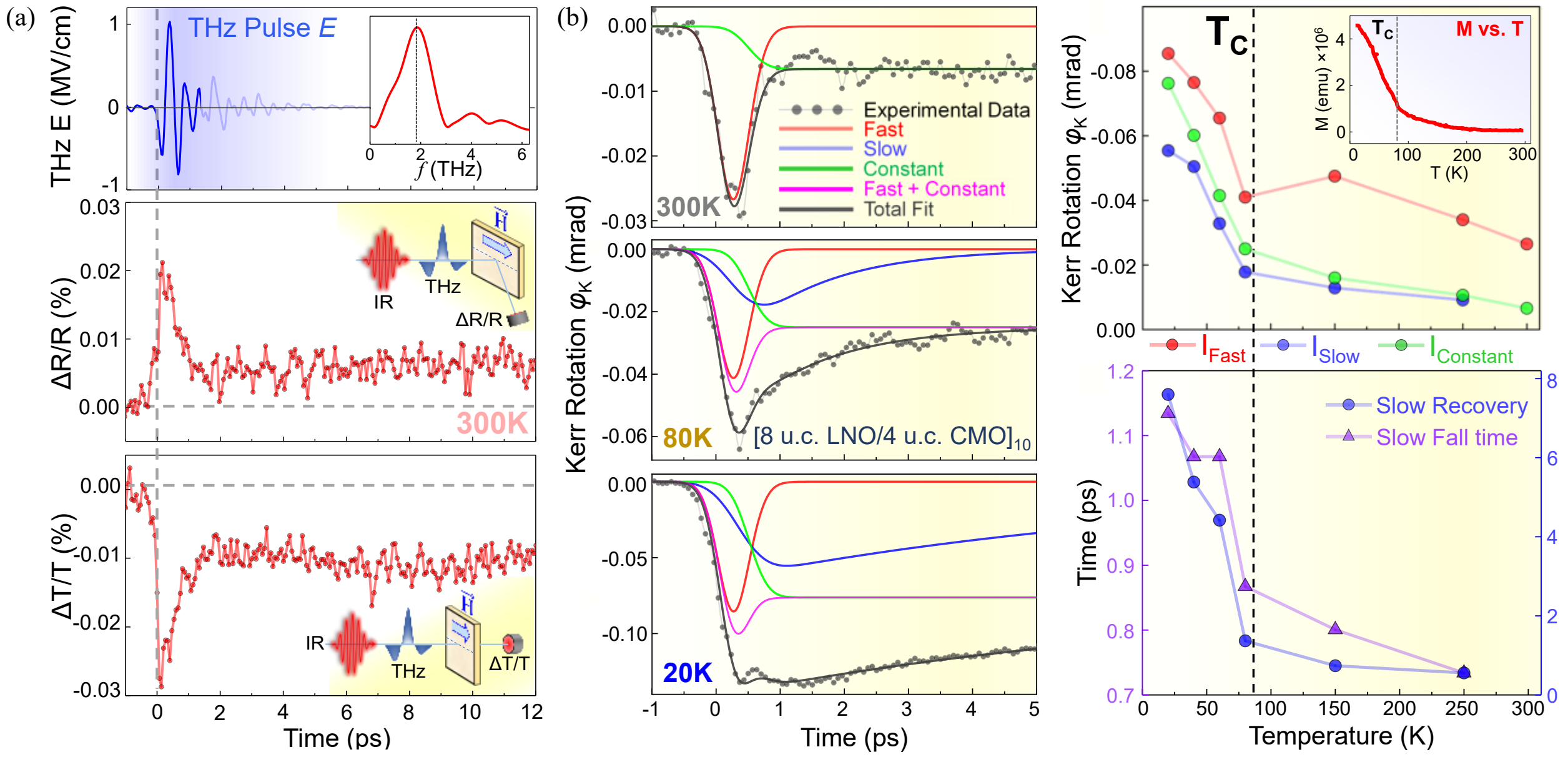

**Figure 9.** From static characterization to ultrafast control in $LaNiO_3/CaMnO_3$. (a) Single-cycle THz excitation and time-resolved reflectivity and transmission at 300 K. (b) Temperature-dependent Kerr responses and their decomposition, showing pronounced changes in the amplitudes and characteristic times of several components near the interfacial ferromagnetic transition at ~80 K. Adapted from Derrico et al. [44] under CC BY 4.0. © 2025 The Authors. Published by Wiley-VCH GmbH.

A complementary approach is to drive the reconstructed exchange network out of equilibrium. LNO/CMO offers a starting point because its static magnetism is tied to the electronic state of LNO and to the reconstructed CMO interface. Derrico *et al.* used intense single-cycle terahertz (THz) electric-field pulses to perturb an 8LNO/4CMO superlattice whose static interfacial magnetism had already been characterized by XMCD and XRMR [44]. Figure 9(a) summarizes the THz excitation and the time-resolved reflectivity and transmission at 300 K. Figure 9(b) shows the Kerr response across the interfacial Curie temperature. Its decomposition shows that the amplitudes and characteristic times of several components of the magnetic response change sharply near the transition at approximately 80 K. The interpretation proposed in that work involves a sub-picosecond electronic response and rapid demagnetization associated with THz-driven nonequilibrium currents, followed by slower angular momentum transfer between the spins and the lattice. The experiment therefore demonstrates that a single-cycle THz pulse can drive the coupled electronic and magnetic state at the interface away from equilibrium. Related THz-driven spin-lattice dynamics have been discussed in metallic ferromagnets [55].

The most demanding extension is to combine THz excitation with element- and depth-resolved X-ray measurements. In NNO/CMO, comparing time-resolved XMCD at the Mn and Ni edges could reveal a delay between the two sublattice responses. Resonant reflectivity could then follow any change in the shape of the magnetic depth profile during demagnetization. In both LNO/CMO and NNO/CMO, those depth profiles could be compared with pump–probe photoemission measurements of the accompanying electronic and valence changes. X-ray-detected ferromagnetic resonance and resonant reflectometry already demonstrate the feasibility of element- and depth-resolved dynamical measurements [56,57].

As oxide heterostructures grow more complex, assigning a magnetic signal to an individual element becomes more important. XMCD can isolate the response of an atomic species and, when distinct features can be resolved at its absorption edge, identify which valence states carry its polarization. The same sensitivity that motivated the early experiments on magnetic X-ray dichroism [13,14] now makes it possible to map the magnetic depth profile of a buried layer [21] and track its magnetization in time [56].

A small transfer of charge across a CMO/CRO interface may polarize several Mn sites. The spatial extent and strength of that response depend on the exchange paths available near the interface, which are sensitive to local bonding and defects. The nickelate interfaces illustrate how those paths can be tuned. When LNO becomes insulating, the interfacial Mn valence gradient falls below experimental sensitivity and the Mn polarization weakens. In NNO/CMO, reconstructed Ni states participate directly in the magnetic response. Tuning the neighboring oxide can change both the strength of interfacial magnetism and the sublattices that carry it.

The experimental challenge is to determine which exchange processes stabilize the reconstructed many-body state. XMCD identifies the magnetic sublattice, and its line shape can reveal which electronic configurations carry the polarization. Comparing the valence profile inferred from photoemission with the magnetic profile from resonant scattering or reflectivity can establish how closely the two coincide. Varying the nickelate thickness in LNO/CMO then tests the proposed connection between the electronic and magnetic responses. Following both responses after excitation could reveal any delay between the electronic change in the neighboring layer and the magnetic response at the interface.

## Acknowledgments

S.S., U.M.J., and A.X.G. acknowledge support from the U.S. Air Force Office of Scientific Research (AFOSR) under Award No. FA9550-27-1-B033. A.X.G. also gratefully acknowledges support from the Alexander von Humboldt Foundation. J.C. and M.K. acknowledge support from the U.S. Department of Energy, Office of Science, Office of Basic Energy Sciences, under Award No. DE-SC0022160. The authors thank the collaborators and students who carried out the original studies and the beamline scientists who made the measurements possible. The cited publications acknowledge the funding for each study. The authors thank the guest editors of the Focus Collection in honor of Professor Gerrit van der Laan for the invitation to contribute this Review.

## Data availability statement

No new data were generated or analyzed specifically for this Review. Data supporting the studies discussed are available from the corresponding original publications and their associated repositories or authors.

**ORCID iDs:**

| | |
|---|---|
| Sharup Sheikh | 0009-0000-8321-3543 |
| Jay R. Paudel | 0000-0002-3173-3018 |
| Abigail M. Derrico | 0000-0001-8053-1810 |
| Uditha M. Jayathilake | 0009-0008-7284-6327 |
| Christoph Klewe | 0000-0002-5816-5647 |
| Mikhail Kareev | 0009-0001-8838-5608 |
| John W. Freeland | 0000-0003-4814-5308 |
| Jak Chakhalian | 0000-0001-8168-9441 |
| Alexander X. Gray | 0000-0002-7634-4294 |